# Closed-Form Physics-Based Estimation of Galactic Cosmic Ray-Induced Single-Event Latchup Rates in Digital Electronics

**G. I. Zebrev, N. N. Samotaev, R. G. Useinov, A. A. Mateiko, G. A. Mashentsev, A. S. Rodin**

Micro- and Nanoelectronics Department, National Research Nuclear University MEPHI (Moscow Engineering Physics Institute); Moscow, Russia; gizebrev@mephi.ru (G.Z.); nnsamotaev@mephi.ru (N.S.); rust.us@mail.ru (R.U.); glebmashentsev@gmail.com (G.M); aamateiko@mephi.ru (A.M.); asrodin@mephi.ru (A.R.).

**Abstract:** A physics-based analytical methodology is presented for the closed-form estimation of Single-Event Latchup (SEL) rates in digital CMOS integrated circuits exposed to galactic cosmic-ray heavy ions. Analytical expressions for the SEL cross section are derived with allowance for the angular distribution of incident particles, establishing a direct relation to parameters obtained from standard ground-based tests at normal incidence. Exact analytical averaging over the full solid angle is performed to account for the isotropic nature of the space radiation flux. By combining this angle-averaged response with a power-law approximation of the differential linear energy transfer (LET) spectrum, a closed-form estimate of the orbital SEL rate is obtained for a specified orbit and shielding configuration. Furthermore, an effective SEL cross section is introduced as a parameter governed solely by intrinsic circuit characteristics, which decouples device sensitivity from the external radiation environment. The proposed approach is demonstrated through a practical rate calculation for a geostationary orbit.

## 1. Introduction

The modern space industry increasingly relies on commercial off-the-shelf (COTS) electronic components to boost onboard computing performance and minimize costs. However, these components are highly vulnerable to space radiation, with galactic cosmic rays (GCR) being a primary source of single-event latchups (SEL) in space [1]. Among single-event effects, SEL is a major threat because it activates parasitic thyristors in CMOS circuits, causing sudden current surges, overheating, and permanent hardware damage. Evaluating the SEL rate for a specific orbit based on ground-test results is vital for screening components early and ensuring system reliability [2, 3, 4, 5, 6]]. Yet, existing calculation methods are often user-unfriendly, opaque, and require either cumbersome computations or expensive ground testing [7, 8, 9, 10].

The modern space industry increasingly relies on commercial off-the-shelf (COTS) electronic components to boost onboard computing performance and minimize costs. However, these components are highly vulnerable to space radiation, with galactic cosmic rays (GCR) being a primary source of single-event latchups (SEL) in space. Among single-event effects, SEL is a major threat because it activates parasitic thyristors in CMOS circuits, causing sudden current surges, overheating, and permanent hardware damage. Evaluating the SEL rate for a specific orbit based on ground-test results is vital for screening components early and ensuring system reliability. Yet, existing calculation methods are often user-unfriendly, opaque, and require either cumbersome computations or expensive ground testing.

To address these limitations, the aim of this study is to develop a transparent, fast, and cost-effective analytical methodology for estimating the orbital SEL rate by directly translating standard ground-test parameters into real spaceflight conditions.

## 2. Mathematical Formalism and Applications

### *2.1. Parameterization of the Single Event Latchup cross section*

The probability of single-event latchup (SEL) depends directly on the charge collected within a device's sensitive volume. Because this charge cannot be measured directly during heavy-ion irradiation, standard predictive models rely on the ion's linear energy transfer (LET, $\Lambda$ ). Under this approximation, the experimental SEL cross section under normal beam incidence is expressed as [11, 12]

$$\sigma_{SEL} = A \exp\left( -\frac{\Lambda_C}{\Lambda} \right) , \tag{1}$$

where A is the maximum experimental cross section (representing the effective area sensitive to latchup) and $\Lambda_C$ is the critical LET (characterizing the device's radiation sensitivity) [13]. Both parameters are extracted from standard ground-test data obtained at normal incidence. The critical $\Lambda_C$ in this model must not be confused with the traditional Weibull threshold parameter $\Lambda_{TH}$. While $\Lambda_{TH}$ fits the onset of very low measured cross sections, $\Lambda_C$ dictates how the cross-section scales toward its maximum value. An approximate relation between these two parameterizations can be derived by matching characteristic points

$$\Lambda_C = \Lambda_{TH} \ln\left( \frac{A}{\sigma_{SEL,\min}} \right) . \tag{2}$$

For typical CMOS integrated circuits, this conversion yields

$$\Lambda_C \cong (9-14) \times \Lambda_{TH} . \tag{3}$$

This significant difference highlights why parameter conversion must be handled with care when comparing results across different calculation frameworks.

### *2.2. Angular Distribution and Solid Angle Averaging*

Equation (1) defines the SEL cross section for a single fixed direction, typically normal to the chip surface $\theta = 0$. In space, however, the cosmic-ray flux is isotropic. As an ion strikes a device at an oblique angle $\theta > 0$ its path length through the sensitive region increases. This extended path de-posits more energy, significantly raising the probability of SEL. Assuming a thin slab geometry for the sensitive volume (where thickness $t_{eff}$ ) is much smaller than the lateral dimensions), the angular dependence of the cross section is written as

$$\sigma_{SEL}(\Lambda, \theta) = A \exp\left( -\frac{\Lambda_C}{\Lambda} \frac{t_{eff}}{s} \right) = A \exp\left( -\frac{\Lambda_C}{\Lambda} \cos\theta \right) . \tag{4}$$

For typical integrated-circuit geometry, this approximation yields a simple analytical expression for the angular dependence. In space, however, the heavy-ion flux can be considered isotropic. Therefore, estimating the SEL rate requires the cross section averaged over particle arrival directions rather than the cross section at a single fixed angle. For an isotropic flux, the solid-angle averaged cross section $\langle \sigma(\Lambda) \rangle$ can be determined by integration

$$\langle \sigma(\Lambda) \rangle = \int \sigma(\Lambda, \theta) |\cos\theta| \, d\cos\theta = 2A \int_0^1 d\mu \mu \exp\left( -\frac{\Lambda_C}{\Lambda} \mu \right) \tag{5}$$

where $\mu = \cos(\theta)$. Integrating Eq. (4) yields a closed-form analytical expression

$$\langle \sigma_{SEL}(\Lambda) \rangle = 2A \left( \frac{\Lambda}{\Lambda_C} \right)^2 \left( 1 - \left( 1 + \frac{\Lambda_C}{\Lambda} \right) \exp\left( -\frac{\Lambda_C}{\Lambda} \right) \right) . \tag{6}$$

The resulting expression has a simple asymptotic form for large critical LET values:

$$\langle \sigma_{SEL}(\Lambda) \rangle \cong \begin{cases} 2A \left( \dfrac{\Lambda}{\Lambda_C} \right)^2 , & \Lambda < \Lambda_C, \\ A, & \Lambda >> \Lambda_C. \end{cases} \tag{7}$$

In the limit of extremely high $\Lambda / \Lambda_C$, the averaged cross section approaches the area of the sensitive region, corresponding to the physical situation in which nearly every ion passing through that region triggers latchup. Another important result is the inverse-square dependence of the asymptotic expression on critical LET. This dependence is determined by the geometry of the problem and is independent of the specific LET-spectrum shape.

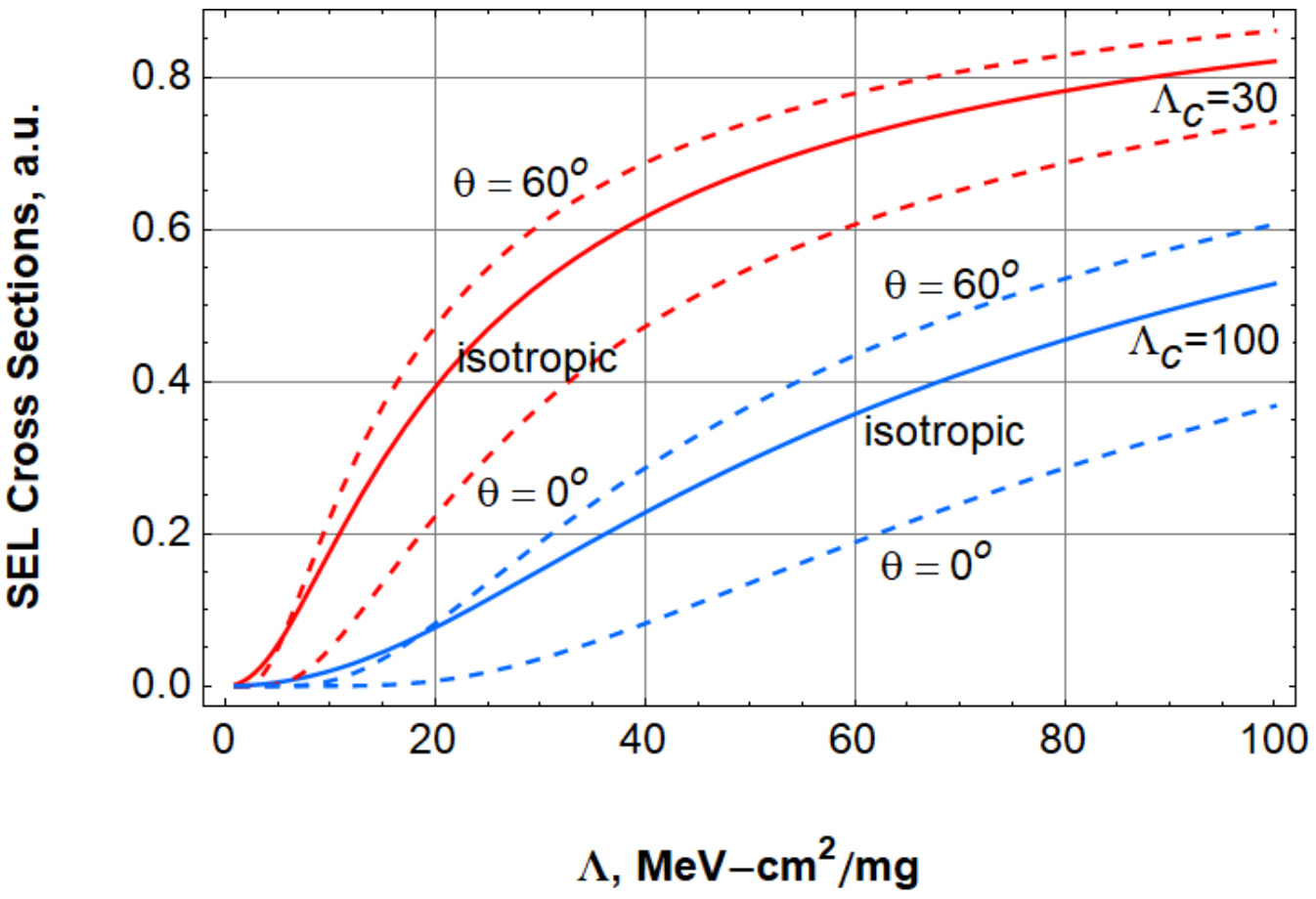

**Figure 1.** Normalized SEL cross section as a function of LET $\Lambda$ for critical LET values $\Lambda_C$ of 30 and 100 MeV× $cm^2$/mg, comparing an isotropic flux with fixed incidence angles $\theta = 0^\circ$ and $\theta = 60^\circ$.

As illustrated in Fig. 1, a calculation assuming normal incidence alone $\theta = 0$ yields a lower bound that systematically underestimates the effective cross section encountered in space. Conversely, using an evaluation at a fixed angle of ($60^o$) provides a more conservative estimate. This comparison clearly demonstrates that mathematical integration over all arrival angles provides the necessary physical baseline for spacecraft design without forcing engineers to perform highly complex and expensive multi-angle accelerator testing.

### *2.3. SEL Rate and Analytical Modeling of the Galactic Cosmic-Ray LET Spectrum*

To calculate the expected number of orbital SEL events without relying on heavy numerical integration of complex orbital curves, a simplified representation of the radiation environment is required. If the angle-averaged cross section is known, the total SEL number events over a specific time interval is determined by integrating the product of this cross section and the differential ion flux [14,15]

$$\mathrm{N}_{SEL} = \int \left\langle \sigma(\Lambda) \right\rangle \Phi_d(\Lambda) d\Lambda . \tag{8}$$

Assuming independent radiation-induced failures follow a standard Poisson process, the probability of failure-free operation $P_{FF}$ during this period is directly related to the expected number of events

$$P_{FF} = \exp(-N_{SEL}), \tag{9}$$

Over the linear energy transfer (LET) range relevant to typical CMOS components, the differential galactic cosmic-ray (GCR) spectrum can be accurately modeled using a power-law approximation [16]. This approach avoids arbitrary fitting parameters by linking the spectrum to a single reference point. The differential flux $\Phi_d(\Lambda)$ and its corresponding integral flux $\Phi(>\Lambda)$ are expressed as

$$\Phi_d(\Lambda) = \frac{2}{\Lambda_r} \left( \frac{\Lambda_r}{\Lambda} \right)^3 \Phi(>\Lambda_r), \Phi(>\Lambda) = \left( \frac{\Lambda_r}{\Lambda} \right)^2 \Phi(>\Lambda_r), \tag{10}$$

where, $\Lambda_r$ is a designed reference LET (conveniently $\Lambda_r$ defined as 1 MeV×$cm^2$/mg), and $\Phi(>\Lambda_r)$ is the integral ion flux with LET above this reference value for the targeted orbit and mission duration. This power-law formulation captures the steep drop in ion abundance at higher energy levels, establishing a clean analytical baseline for the subsequent rate estimation.

## 3. The SEL rate and effective cross concept

### *3.1. The SEL Rate*

For typical CMOS integrated circuits, the critical LET ($\Lambda_C$) is relatively high, whereas the flux of cosmic ions possessing such extreme energy transfer values is small. To derive a straightforward, conservative analytical estimate without unnecessary numerical complexity, the power-law approximation can be extended up to a designated maximum LET value, ($\Lambda_m$). This upper integration limit is selected based on optimizing the conservatism of the rate estimation, ensuring it safely encompasses the core region of cosmic-ray ion abundance while truncating the negligible high-energy tail.

Given the inherent flexibility in choosing the upper limit $\Lambda_{\max}$, the minor numerical correction terms resulting from formal integration can be neglected. Analysis of the integral shows that the primary logarithmic term provides the dominant contribution. This simplification maintains the conservative nature of the model while yielding a clear, closed-form expression

$$\mathrm{N}_{SEL}\left(\Lambda_r < \Lambda < \Lambda_C\right) \cong 4A\left(\frac{\Lambda_r}{\Lambda_C}\right)^2\left(\ln\left(\frac{\Lambda_m}{\Lambda_r}\right)\right)\Phi\left(> \Lambda_r\right). \tag{11}$$

This spectral extension and the conservative role of the $\Lambda_m$ limit is schematically illustrated in Fig. 2, alongside the power-law approximation applied to a geostationary orbit radiation environment.

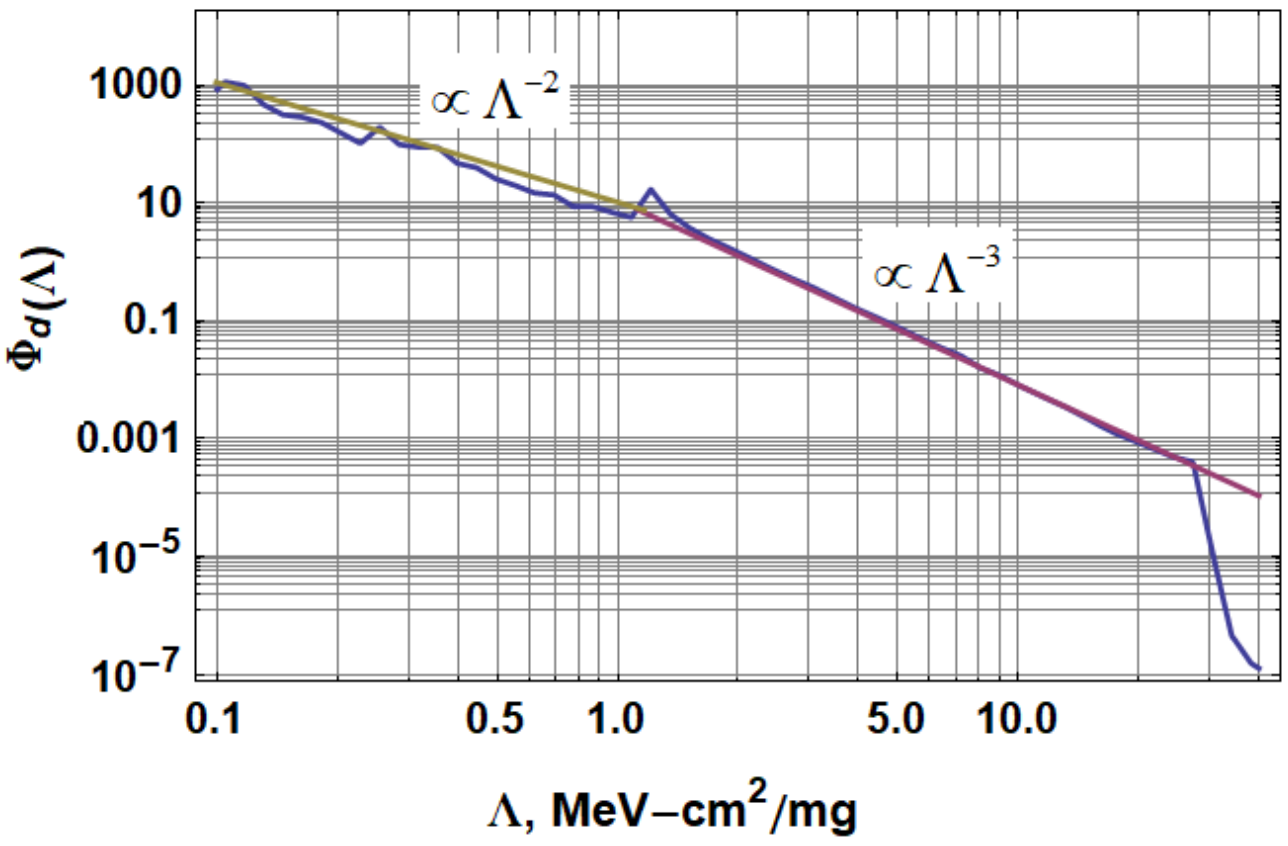

(a)

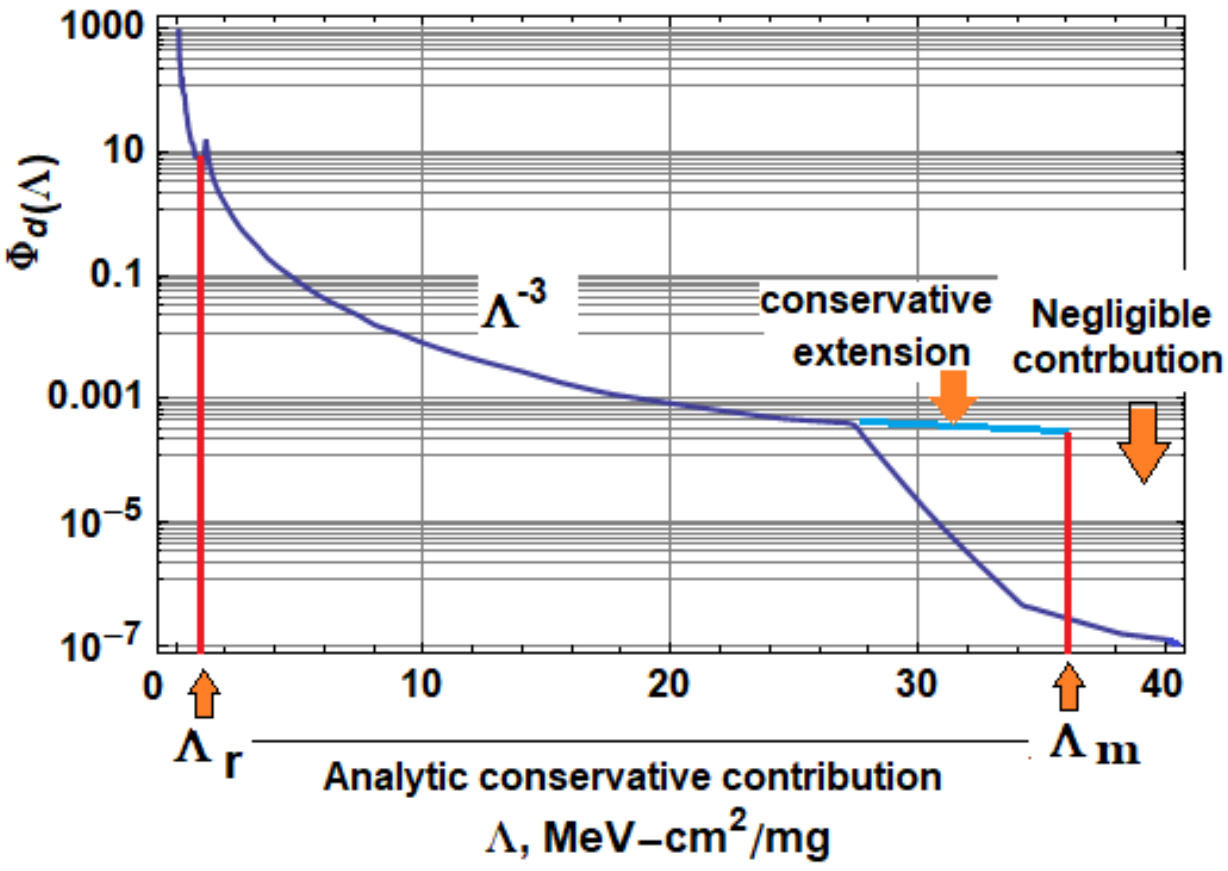

(b)

**Figure 2.** Power-law approximation of the differential galactic cosmic-ray LET spectrum in geostationary orbit (a), and schematic illustration of extending the power-law approximation to obtain a conservative analytical estimate (b).

### *3.2. The Effective Cross Section Concept*

The resulting expression in Eq. (11) couples both the internal parameters of the integrated circuit and the external characteristics of the space radiation field. To isolate the intrinsic properties of the device from environmental factors, it is advantageous to introduce an effective SEL cross-section $\sigma_{SEL}^{eff}$ that depends solely on the component architecture and technology.

$$\sigma_{SEL}^{eff} = \frac{\int \left\langle \sigma_{SEL}\left(\Lambda\right)\right\rangle \Phi_d\left(\Lambda\right) d\Lambda}{\Phi\left(\Lambda > \Lambda_r\right)} \cong 4A\left(\frac{\Lambda_r}{\Lambda_C}\right)^2 \ln\left(\frac{\Lambda_m}{\Lambda_r}\right) \equiv c_{eff}\left(\Lambda_C\right)\mathrm{A}. \tag{12}$$

The dimensionless coefficient introduced here, $c_{eff}$ represents the effective SEL probability given a direct heavy-ion strike within the total sensitive area of the integrated circuit

$$c\left(\Lambda_C\right) \cong 4\left(\frac{\Lambda_r}{\Lambda_C}\right)^2 \ln\left(\frac{\Lambda_m}{\Lambda_r}\right) << 1, \tag{13}$$

By leveraging this effective cross-section, the total expected number of orbital SEL events simplifies to a direct product of the device-specific cross-section and the integral ion flux

$$\mathrm{N}_{SEL} = \sigma_{SEL}^{eff}\,\Phi\left(> \Lambda_r\right) = c_{eff}\left(\Lambda_C\right) N_{stike}, \tag{14}$$

where $N_{stike}$ represents the expected number of ions impacts on the IC sensitive area under consideration.

Consequently, the ratio of actual latchup events to total ion strikes is fundamentally governed by the ratio of the on-orbit effective cross-section to the maximum experimental cross-section $A$. The transition from the exponential Eq. (4) to the inverse-square law dependence is a direct consequence of solid-angle averaging. Physically, the sharp (exponential) increase in the cross-section at large angles of incidence is compensated by the small solid angle for oblique trajectories. This geometric trade-off shifts the dominant contribution of the isotropic flux integral toward oblique directions, naturally transforming the steep exponential drop-off observed in accelerator beams into a smooth, on-orbit inverse-square dependence.

From a geometric standpoint, this inverse-square invariant is a rigorous property of isotropic flux integration over a planar, quasi-two-dimensional sensitive region. It demonstrates that on-orbit SEL scaling is fundamentally governed by the multi-directional arrival geometry of cosmic rays rather than the specific exponential parameters of single-angle accelerator beams.

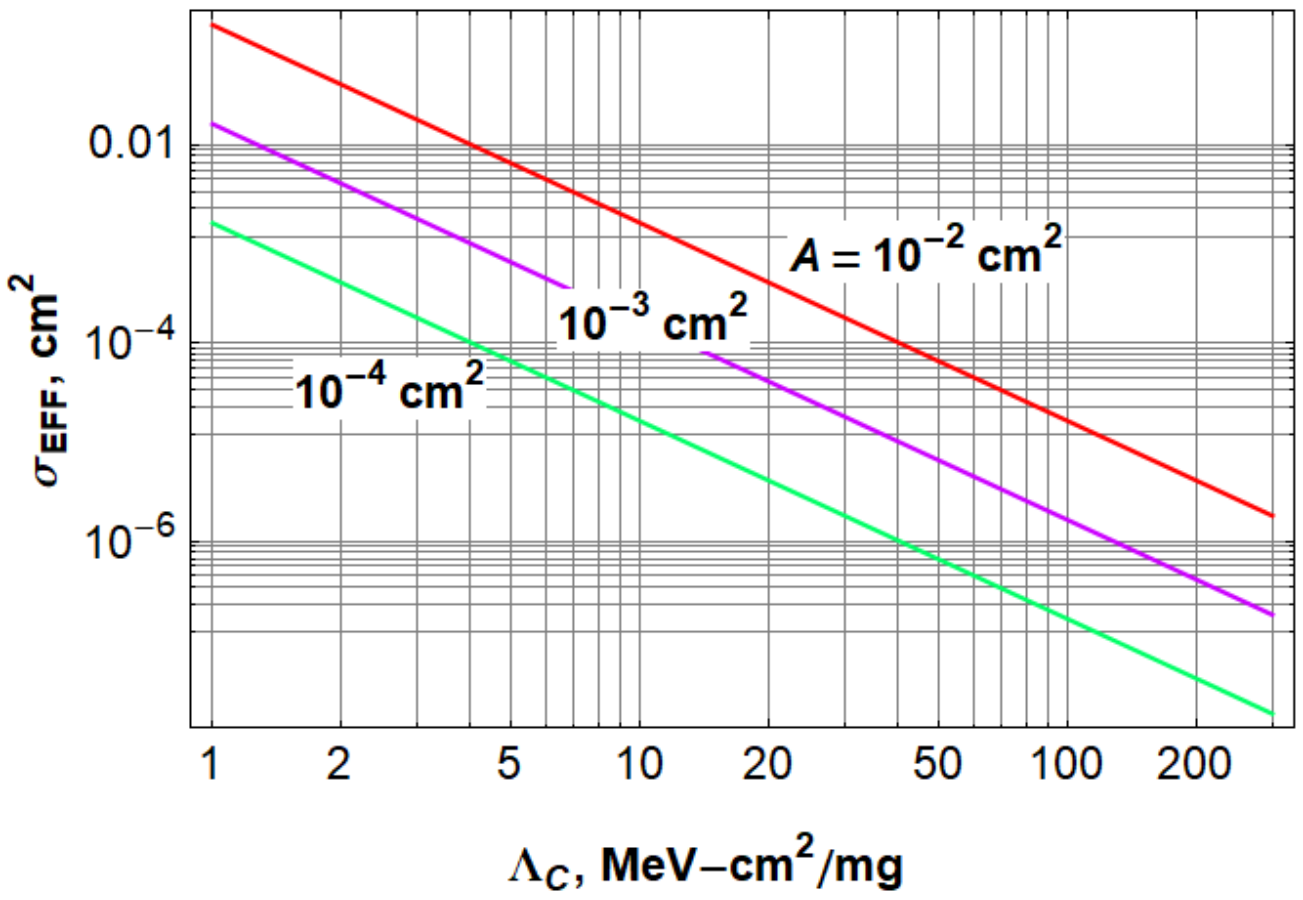

**Figure 3.** which plots the effective SEL cross-section $\sigma_{SEL}^{eff}$ against the critical LET $\Lambda_C$ on a double logarithmic scale for distinct sensitive areas $A = 10^{-2}$, $10^{-3}$, and $10^{-4}$ $cm^2$

Fig.3 illustrates the analytical behavior derived in Eq. (12) with inverse-square scaling law. This power-law dependence is a fundamental geometric invariant resulting from solid-angle averaging over an isotropic cosmic flux. Furthermore, the constant vertical shifting between the lines demonstrates that the maximum experimental cross-section $A$ scales linearly as an independent geometric factor. Consequently, Fig. 3 functions as a practical engineering nomograph for rapid screening: by plotting standard ground-test parameters A and $\Lambda_C$ onto this chart, spacecraft designers can immediately determine the on-orbit effective cross-section without performing complex numerical orbital simulations.

### *3.3. Practical Rate Prediction for Geostationary Orbit*

To demonstrate the practical application of the simplified analytical model, consider a commercial off-the-shelf (COTS) CMOS integrated circuit operating for one year in a geostationary orbit (GEO). The device is characterized by an experimentally determined critical LET $\Lambda_C =$ 200 MeV×$cm^2$/mg and an effective sensitive area A = of $10^{-3}$ $cm^2$. Behind standard spacecraft radiation shielding during solar minimum, the integral galactic cosmic-ray flux above the reference threshold $\Phi(> \Lambda_r)$ is assumed to be approximately $10^5$ $cm^{-2}$ per year. To optimize the conservatism of the rate estimation, the upper integration limit for the power-law spectrum is selected as $\Lambda_m =$ 100 MeV×$cm^2$/mg, safely encompassing the core region of cosmic-ray ion abundance while truncating the negligible high-energy tail. Under these environmental parameters, the expected number of cosmic ions striking the device area $N_{stike}$ is of order 100 per year. Substituting these values into the streamlined analytical framework yields a logarithmic factor of $\ln(\Lambda_m / \Lambda_r) \cong$ 4.6. According to Eq. (13), this results in a dimensionless latchup efficiency coefficient of $c_{eff} \cong 4.6 \times 10^{-4}$. Consequently, the on-orbit effective SEL cross-section computed via Eq. (12) is $\sigma_{SEL}^{eff} \cong 4.6 \times 10^{-7}$ $cm^2$. Using Eq. (14), the expected orbital SEL rate $N_{SEL}$ is determined to be 0.046 events per year. This baseline failure rate corresponds to a Mean Time Between Failures (MTBF) of

$$MTBF = 1 / N_{SEL} \cong 21.7 \text{ years},$$

and a probability of failure-free operation over one year of

$$P_{FF} = \exp(-N_{SEL}) \cong 1 - N_{SEL} \cong 0.954.$$

Under identical conditions, but for a component with a lower critical LET of $\Lambda_C =$ 100 MeV×$cm^2$/mg, a simple scaling immediately yields a direct fourfold increase in the efficiency coefficient $c_{eff} \cong 18.4 \times 10^{-4}$ and an effective cross-section of $\sigma_{SEL}^{eff} \cong 18.4 \times 10^{-7}$ $cm^2$ and, hence, a proportional fourfold rise in the expected failure rate to $N_{SEL} \cong$ 0.184 per year ($MTBF \cong 5.4$ years).

These numerical examples emphasize that the effective cross-section in an isotropic orbital radiation field is nearly 3 orders of magnitude lower than the maximum experimental cross-section $A$ obtained at normal beam incidence during ground-based testing. This pronounced difference underscores the necessity of employing the effective cross-section framework to accurately capture the geometric and spectral realities of the space environment without relying on overly conservative raw accelerator data.

This clear, immediate comparison demonstrates that instead of executing intensive numerical re-integration of orbital spectra for every component variation, engineers can perform rapid, transparent sensitivity analyses and margin evaluations across hundreds of commercial off-the-shelf (COTS) components using simple analytical estimates.

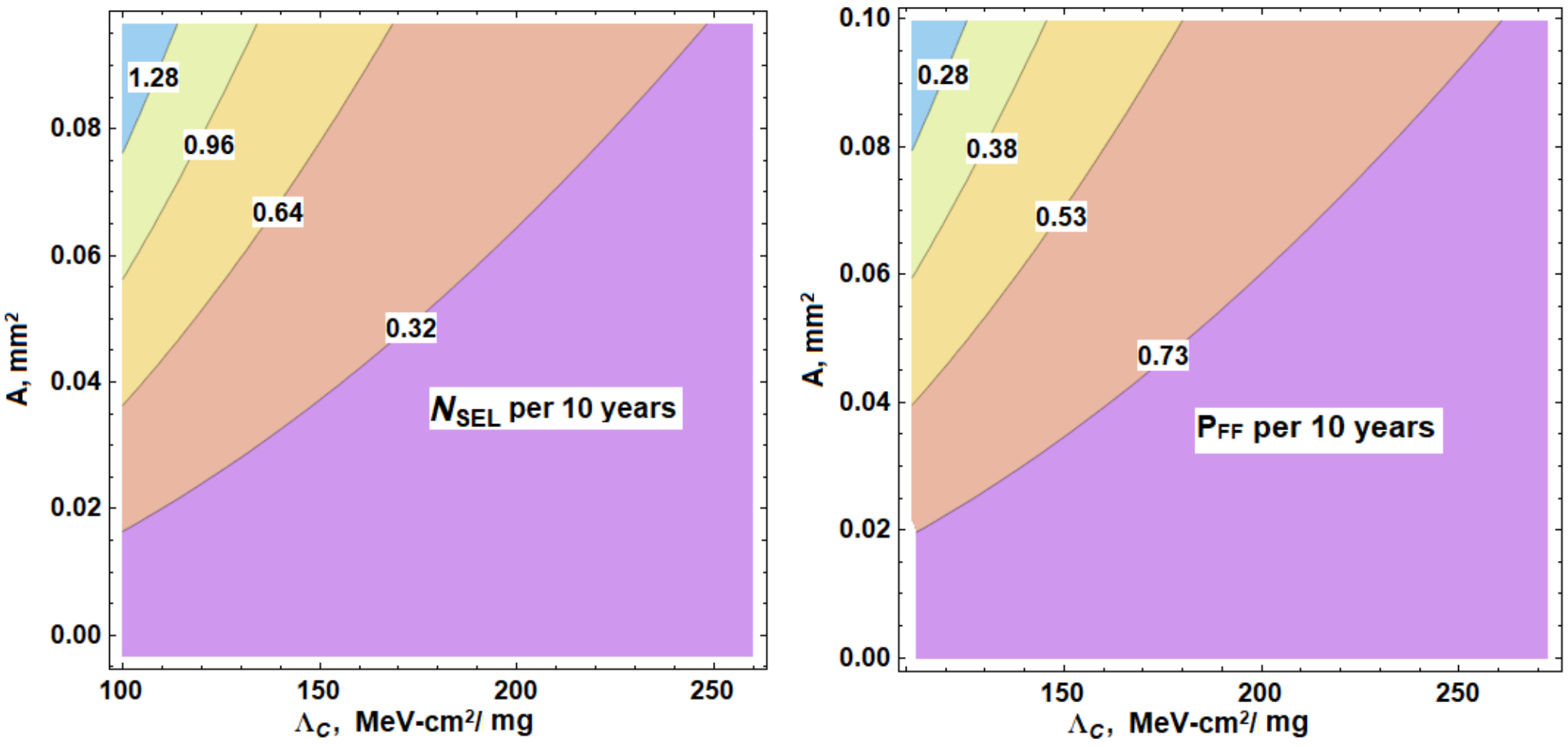

(a) (b)

**Figure 4.** Contour plots of the expected number of NSEL (a) and the probability of failure-free operation (b) over 10 years, calculated for $\Phi(> \Lambda_r) = 10^5$ $cm^{-2}$/yr as functions of the experimentally determined critical LET $\Lambda_C$ and sensitive area (A).

To assist spacecraft designers in conducting rapid component screening, Fig. 4 provides comprehensive parametric contour maps. These plots display the expected number of latchup events $N_{SEL}$ and the corresponding probability of failure-free operation $P_{FF}$ over a standard 10-year mission duration as simultaneous functions of the experimentally determined parameters $\Lambda_C$ and $A$.

## Conclusion

The primary utility of introducing the effective SEL cross-section concept lies in its unique ability to factorize and independently scale the distinct physical contributors to orbital failure rates. As defined by the analytical structure of Eq. (11) and Eq. (14), the on-orbit rate prediction is decomposed into a highly flexible product that enables three independent vectors of engineering scaling:

1. Geometric Scaling ($A$): The expected rate scales linearly with the maximum experimental saturation cross-section, isolating the purely physical area of the sensitive region as an independent multiplier.

2. Circuit-Level Hardness Scaling ($\Lambda_C$): The on-orbit response is governed by the rigid $\Lambda_C^{-2}$ geometric invariant. Consequently, variations in device radiation sensitivity can be evaluated instantaneously; for example, reducing the critical LET by a factor of two leads to an exact fourfold amplification of the failure rate.

3. Environmental Flux Scaling $\Phi(> \Lambda_r)$**:** Changes in the radiation environment - whether driven by shifting to a different spacecraft orbit or accounting for solar activity ("space weather") fluctuations—are scaled linearly through the integral flux reference point without altering the device-specific parameters.

This factorized algebraic coupling entirely eliminates the requirement to execute intensive numerical re-integration of cosmic-ray spectra for every individual design iteration or environment modification, allowing rapid margin and sensitivity analyses to be performed instantly.

Furthermore, this streamlined analytical framework circumvents several distinct limitations inherent to conventional single-event effect (SEE) calculation suites:

(i) <u>Elimination of geometric arbitrariness</u>: Unlike traditional rectangular parallelepiped (RPP) codes that require selecting subjective three-dimensional dimensions for the sensitive volume—introducing non-physical uncertainty into the workflow—the proposed model treats the sensitive region as a quasi-two-dimensional plane. This reduces the input requirements to just two macroscopic, experimentally accessible parameters ($A$ and $\Lambda_C$).

(ii) <u>Reduction of experimental overhead</u>: Conventional frameworks heavily rely on multi-parameter Weibull distributions, which force testing engineers to conduct exhaustive accelerator runs at numerous intermediate LET points to accurately fit the threshold onset curve. Our method utilizes solid-angle integration to physically model how the isotropic cosmic flux smooths the threshold, rendering a single normal-incidence experimental boundary point sufficient for reliable rate prediction.

(iii) <u>Mathematical stability and closed-form clarity</u>: Rather than relying on computationally intensive numerical routines along complex orbital curves—which frequently suffer from mathematical sensitivity due to artificial, adjustable upper integration limits—the developed framework provides a stable, closed-form analytical equation. By incorporating a physically grounded maximum LET boundary ($\Lambda_m$)) derived from space radiation abundance constraints, the model optimizes calculation conservatism while maintaining absolute algebraic transparency.

In conclusion, the developed methodology successfully bridges the gap between single-angle laboratory testing and real multidirectional spaceflight conditions. The model rigorously demonstrates that the sharp exponential cross-section increase observed at large angles of incidence is geometrically compensated by the small solid angle for oblique trajectories. This fundamental trade-off naturally transforms the steep accelerator-beam threshold into a smooth on-orbit inverse-square dependence. Combining physical consistency with minimal input requirements, this closed-form framework serves as a fast, transparent, and robust engineering tool for the rapid radiation screening of commercial off-the-shelf (COTS) electronic components during the initial design phases of spacecraft instrumentation.